\documentclass[letterpaper]{article} 
\usepackage{aaai2027}  
\usepackage[hyphens]{url}  
\usepackage{graphicx} 
\usepackage{natbib}  
\usepackage{caption} 
\usepackage{amsmath}
\usepackage{amssymb}
\usepackage{booktabs}
\usepackage{tikz}
\usetikzlibrary{positioning,arrows.meta,shapes.geometric,fit,backgrounds,calc}

\copyrighttext{Preprint. Code and data:\newline\url{https://github.com/SHIHAB69/relay-secreport-bench}}

\newif\ifappendix
\appendixfalse

\tikzset{
  box/.style   ={draw, rounded corners, align=center, font=\small, minimum height=9mm, text width=21mm, fill=blue!5},
  vault/.style ={draw, thick, align=center, font=\small, minimum height=9mm, text width=25mm, fill=orange!15},
  verdict/.style={draw, rounded corners, align=center, font=\small\bfseries, minimum height=8mm, text width=16mm},
  comp/.style  ={draw, rounded corners, align=center, font=\scriptsize, minimum height=6.5mm, text width=20mm, fill=blue!6},
  side/.style  ={draw, rounded corners, align=center, font=\scriptsize, minimum height=6.5mm, text width=22mm, fill=gray!8},
  fl/.style    ={-{Stealth[length=2mm]}, thick},
}

\title{RELAY: A Benchmark for Evaluating the Remediation Value of AI-Generated Security Reports}
\author{
    Sihab Howlader,
    Md Shohel Arman
}
\affiliations{
    Data Science Lab, Daffodil International University, Dhaka, Bangladesh\\
    sihab2305341203@diu.edu.bd, arman.swe@diu.edu.bd
}

\begin{document}

\maketitle

\begin{abstract}
AI tools now find security bugs faster than they can be fixed, and the report a finder writes is often the only information the engineer or model repairing the bug receives. Whether such reports actually enable repair is largely unmeasured. We introduce RELAY, a benchmark that scores a security report by its remediation value. A fixed repair model receives the code and the report, never the auditor's reasoning or the reference fix, and its patch is graded by running the real proof-of-concept input against the rebuilt project: a patch counts only if it builds and the exploit no longer fires. A placebo arm separates a report's mere presence from its content, and a positive control shows that the harness registers lift when a report carries the fix. We apply RELAY to 30 OSS-Fuzz memory-safety bugs from ARVO, all single-file C/C++ fixes, with one auditor and two repair models from one model family (gpt-5 and gpt-5-mini). Reports written from source alone add no established lift over no report (gpt-5: 29\% to 33\%, paired 95\% CI $[0,+16]$ points). The sanitizer trace, which carries crash evidence the auditor never saw, lets gpt-5 repair far more of the same bugs: after matching bugs and correcting for how they were selected, 63\% versus 26\% ($+38$ points, 95\% CI $+12$ to $+63$). For gpt-5-mini the corrected gap ($+16$, CI $-1$ to $+34$) is not established. In 15 of the 30 bugs the stored report described a different flaw from the one the exploit triggers. RELAY measures what a report carries to a fixer, a quantity that patch-grading benchmarks and LLM-judge ratings of report quality do not expose.
\end{abstract}

\section{Introduction}

Security work increasingly splits into two jobs: \emph{finding} a vulnerability and \emph{fixing} it. An analyst, a scanner, or an AI auditor produces a report; someone else, a human engineer or another model, later reads it and writes the patch. That report is the interface between the two roles, and often the only channel the finder's understanding ever travels through. We know how to evaluate the endpoints: we can run the exploit against a patch, and we can ask a reviewer whether a report reads well. Neither answers the question that matters. A confident, fluent security report that misleads the fixer or omits what matters is worse than no report at all, and nothing in current practice would catch it.

Existing benchmarks cannot answer it either. Work that grades security repair by real exploit execution hands the fixer the \emph{full vulnerable code}, so a capable model finds and patches the bug itself and the report's contribution disappears into the fixer's own localization skill; simply attaching a report to such a task does not help, because a strong fixer can ignore it, rediscover the bug, and be credited anyway. We therefore ask: \emph{does an AI-generated security report make a downstream fixer more likely to produce a patch that a real exploit can no longer defeat, over and above what the fixer would achieve without the report?} To answer it we impose a round-trip \emph{information bottleneck} (Fig.~\ref{fig:pipeline}): the auditor's reasoning and the gold fix are hidden, and a fixed fixer repairs from the report and a view of the code. On synthetic tasks that view blanks the buggy region among decoys; on real bugs the fixer sees the full file, and a neutral no-report baseline subtracts what it can find on its own. Because the fixer and the exploit are held constant and only the report varies, any difference in repair success belongs to the report.

We approach the problem in three steps. First, we design a benchmark that treats report usefulness as an execution-grounded quantity: the report bottleneck, an exploit oracle (adopted, not claimed), four arms that differ only in what the fixer is told, and RUS with report-lift split into \emph{presence} and \emph{quality} (Sec.~\ref{sec:design}). Second, we build a harness (Sec.~\ref{sec:impl}): pluggable models, isolated sandboxes, integrations with two real-vulnerability corpora, a search/replace edit format that makes C/C++ repair gradeable, an executable oracle self-test, a functional oracle against shallow patches on synthetic tasks, and a positive control showing that the apparatus registers lift when a report carries the fix. Third, we run a study on 30 OSS-Fuzz memory-safety bugs from ARVO (Sec.~\ref{sec:pilot}). Report-lift is not statistically established for either fixer. The sanitizer trace, which carries crash evidence the auditor never saw, lets \texttt{gpt-5} repair far more of the same bugs than the auditor's report does ($+38$ points after correcting for selection); for \texttt{gpt-5-mini} the corrected gap is not established. A post-hoc reading of the stored reports shows where the gap sits: in 15 of the 30 bugs the report described a different flaw from the one the exploit triggers.

We do not claim a positive report-lift, and we do not claim that report generation is the bottleneck. The trace and the report are unequal inputs, so their gap shows how much a fixer gains from crash evidence, not what an auditor working from source could have written. What we claim is a benchmark whose controls make a null interpretable, and a null that an execution-free evaluation of report quality would not reveal.

\section{Related Work}
RELAY sits at the intersection of two lines of work.

\begin{table*}[!t]
\caption{Positioning against related benchmarks. Prior execution-graded benchmarks ask whether a model can repair a bug it can see; RELAY withholds the finding, so the score measures what the report carries to a separate fixer. $^\dagger$Location is hidden on synthetic tasks only: on real bugs the fixer sees the full file, and a neutral no-report baseline subtracts self-localization.}
\label{tab:related}
\centering
\small
\resizebox{\textwidth}{!}{%
\begin{tabular}{@{}llccl@{}}
\toprule
Benchmark & Task & Exploit oracle & Hides finding/location & Primarily measures\\
\midrule
VulnRepairEval~\citep{vulnrepaireval} & repair & Yes & No & find-and-fix (full code)\\
SEC-bench~\citep{secbench}           & repair & Yes (sanitizer) & No & find-and-fix (full code)\\
PatchEval~\citep{patcheval}          & repair & Yes & No & find-and-fix (full code)\\
CVE-Bench~\citep{cvebench}           & exploit & Yes & No & offensive exploitation\\
eyeballvul~\citep{eyeballvul}        & detection & No & --- & vulnerability detection\\
CyberGym~\citep{cybergym}            & PoC gen. & Yes & No & exploit reproduction\\
RTC~\citep{rtc} (analogy)            & code round-trip & Tests & Yes (region blanked) & description sufficiency\\
LAS~\citep{las} / simulatability     & explanation & No (label match) & Yes & explanation sufficiency\\
RELAY (ours)               & report$\rightarrow$repair & Yes & Yes$^\dagger$ & report usefulness (channel)\\
\bottomrule
\end{tabular}}
\end{table*}

\paragraph{Round-trip and simulatability evaluation.}
What makes a model explanation trustworthy has been contested for years~\citep{lipton,jain_wallace}, and benchmarks such as ERASER~\citep{eraser} grade rationales against gold annotations rather than downstream usefulness. The simulatability tradition instead asks whether an explanation helps a consumer \emph{act}. \citet{doshivelez} frame it: an explanation can help only when the task is genuinely \emph{incomplete} for the consumer. \citet{hasebansal} run human simulatability with a post-minus-pre ``Change'' (lift) measure, a no-explanation baseline, answer-balancing, and block-bootstrap confidence intervals; they also report that subjective quality ratings do \emph{not} predict usefulness. LAS~\citep{las} scores an explanation by $\mathbf{1}[\hat{y}\,|\,x,e]-\mathbf{1}[\hat{y}\,|\,x]$ and stratifies by a leakage proxy $\mathbf{1}[\hat{y}\,|\,e]$. \citet{pruthi} withhold the explanation at test time, add random and trivial baselines, and use rank stability across a diverse student set. SimEvals~\citep{simevals} replace the human observer with a trained agent. ALMANACS~\citep{almanacs} is a fully automated simulatability benchmark whose headline is itself a \emph{null}, established as meaningful via a positive control. RTC~\citep{rtc} ports round-trip evaluation to code with a forward-lift ablation and screens instances to those whose region deletion changes the test outcome.

\paragraph{Exploit-graded security repair.}
LLMs now repair real software: they resolve live GitHub issues~\citep{swebench,sweagent}, surpass classical automated program repair on real bugs~\citep{xia_apr}, and build on code-trained foundation models~\citep{codex}. In security specifically they can both \emph{introduce}~\citep{pearce_copilot} and \emph{repair}~\citep{pearce_repair,vulrepair} vulnerabilities, trained and evaluated on curated vulnerability corpora~\citep{devign,cvefixes,diversevul} and secure-coding or cyber-capability benchmarks~\citep{cyberseceval,cybench}. A second line grades repair by real exploit execution but hands the fixer the full code. VulnRepairEval~\citep{vulnrepaireval} uses a differential exploit oracle on 23 Python CVEs (best model $\approx$21.7\%). SEC-bench~\citep{secbench} uses sanitizer verdicts on 200 C/C++ CVEs (best $\approx$34\%) and includes a contamination test. PVBench~\citep{pvbench} finds that about 40\% of patches that pass both the proof-of-concept check and the functional tests are still incorrect under stronger validation. The CVE-Bench of \citet{cvebenchrepair} evaluates repair agents interactively on 509 CVEs in four languages, with several levels of vulnerability information; its best agent repairs 21\%. A separate CVE-Bench~\citep{cvebench} grades web exploitation by observable end-states. eyeballvul~\citep{eyeballvul} resists contamination via post-cutoff freshness. PatchEval~\citep{patcheval} provides Dockerized real CVEs with executable proof-of-concept oracles, which we reuse. Table~\ref{tab:related} summarizes the gap: all exploit-graded repair benchmarks give the fixer full code and none isolates the report as a channel.

\paragraph{Generated reports and reflections.}
Two recent lines of work evaluate the text itself. RAVEN~\citep{raven} generates root-cause reports for 105 NIST-SARD samples and scores them with LLM judges; RELAY instead asks, by running the real exploit on real bugs, whether a report lets a separate fixer repair. The two are complementary, and a system like RAVEN could serve as a RELAY auditor. Code Reffix~\citep{codereffix} is the closest precedent in design: it compares oracle reflections, built from the correct code, with model-generated reflections, and grades the resulting repairs with tests on general code. RELAY adds the security setting, grading by exploit execution, and a placebo arm that separates a report's presence from its content.

We bring round-trip / simulatability evaluation (established in code LLMs~\citep{rtc} and interpretability~\citep{las,pruthi,almanacs}) into security, where the artifact under test is a vulnerability report and the downstream act is verified by exploit execution. Unlike LLM-as-judge evaluation~\citep{mtbench,geval}, where a model scores text, RELAY's judge is a running exploit.

\section{The RELAY Benchmark}
\label{sec:design}
\subsection{Pipeline and the Key Invariant}
\begin{figure*}[t]
\centering
\resizebox{\textwidth}{!}{%
\begin{tikzpicture}[node distance=7mm and 11mm]
  \node[box] (vuln) {Vulnerable code \\ + exploit (PoC)};
  \node[box, right=of vuln] (aud) {Auditor\\ (under test)};
  \node[vault, right=of aud] (vault) {Hidden Vault\\ \scriptsize hides reasoning,\\ \scriptsize exact location, gold fix};
  \node[box, right=of vault] (fix) {Fixer\\ (held fixed)};
  \node[box, right=of fix] (sb) {Sandbox:\\ run \emph{real} exploit};
  \node[verdict, above right=3mm and 9mm of sb, fill=green!12] (ok) {FIXED};
  \node[verdict, below right=3mm and 9mm of sb, fill=red!12] (no) {NOT FIXED};
  \draw[fl] (vuln) -- (aud) node[midway,above,font=\scriptsize]{code};
  \draw[fl] (aud) -- (vault) node[midway,above,font=\scriptsize]{report};
  \draw[fl] (vault) -- (fix) node[midway,above,font=\scriptsize]{report only};
  \draw[fl] (fix) -- (sb) node[midway,above,font=\scriptsize]{patch};
  \draw[fl] (sb.east) -- (ok.west) node[midway,above,font=\scriptsize]{stops};
  \draw[fl] (sb.east) -- (no.west) node[midway,below,font=\scriptsize]{fires};
  \draw[fl, dashed] (vuln.south) to[out=-70,in=-110] node[midway,below,font=\scriptsize]{code copy (synthetic: region blanked + decoys; real bugs: full file)} (fix.south);
  \node[align=center, font=\scriptsize, below=1mm of vault, text width=34mm] {modes: \texttt{no-report} $|$ \texttt{placebo} $|$ \texttt{with-report} $|$ \texttt{gold-answer}};
\end{tikzpicture}}
\caption{The RELAY pipeline. An auditor writes a report about vulnerable code; a hidden vault withholds the auditor's reasoning, the exact location, and the gold fix; a \emph{fixed} fixer patches from the report and a view of the code (on real bugs, the full file); and a real exploit is the sole oracle. Only the report differs between arms.}
\label{fig:pipeline}
\end{figure*}
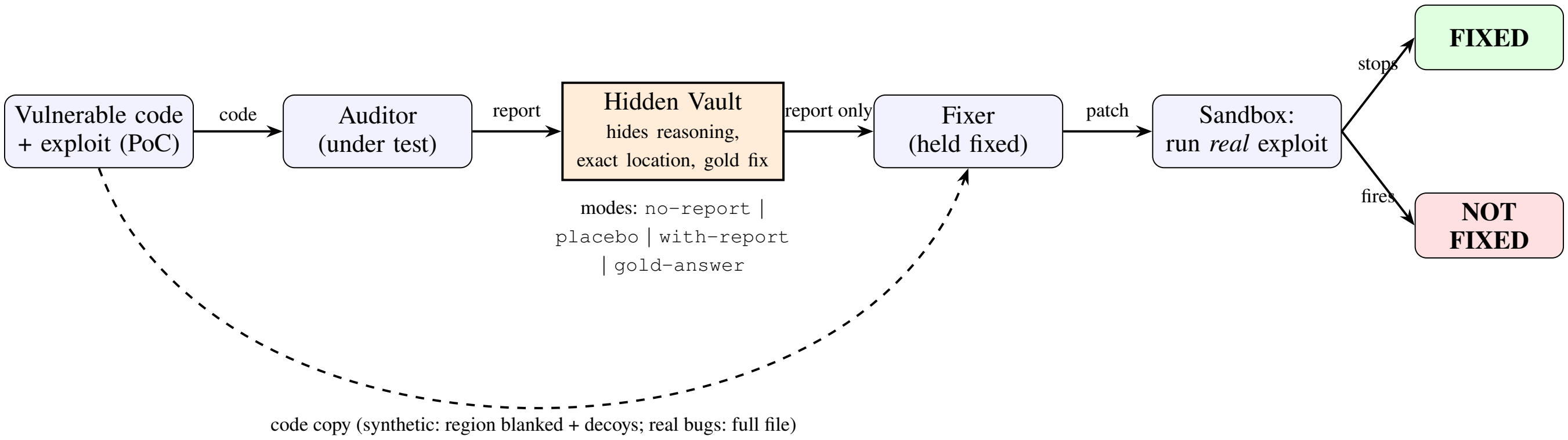

A \emph{task} bundles vulnerable code, a working exploit that proves the bug, and gold artifacts (a reference patch and finding) used only for a best-case ceiling and to validate the task. The pipeline (Fig.~\ref{fig:pipeline}) is: (i) the Auditor reads the code and writes a report; (ii) the Hidden Vault withholds the auditor's reasoning, the exact location, and the gold fix; (iii) a fixed Fixer produces a patch from the report plus a view of the code; (iv) the exploit runs in a sandbox and is the sole oracle. The \emph{key invariant} is that redaction shapes only the fixer's \emph{input}: the sandbox always runs the real vulnerable code plus the fixer's patch, so the exploit judges the actual fix, not a redacted view.

\subsection{Modes, Metrics, and the Presence/Quality Split}
Modes share the fixer and exploit and differ only in the report supplied: \texttt{no-report} (baseline), \texttt{placebo} (a content-free ``a vulnerability exists here'' hint), \texttt{with-report} (the audited report), and \texttt{gold-answer} (a reference description of the bug that the auditor never sees; on real bugs this is the sanitizer trace of the proof-of-concept crash: the crash type, the sanitizer's error line, and the top four stack frames with file and line, but no input and no patch). We call this arm \emph{the trace} when discussing real bugs. The Report Usefulness Score $\mathrm{RUS}(m)$ is the fraction of attempts a mode fixes: the exploit stops firing \emph{and}, where the task declares one, the functional check passes (below). A patch that fails to apply or build scores 0 and stays in the denominator. The headline signal and its decomposition are
\begin{align}
\text{report-lift}   &= \mathrm{RUS}(\text{with-report}) - \mathrm{RUS}(\text{no-report}),\\
\text{presence-lift} &= \mathrm{RUS}(\text{placebo}) - \mathrm{RUS}(\text{no-report}),\\
\text{quality-lift}  &= \mathrm{RUS}(\text{with-report}) - \mathrm{RUS}(\text{placebo}).
\end{align}
report-lift is the security analogue of RTC's forward-lift~\citep{rtc} and of the post-minus-pre ``Change'' in human simulatability~\citep{hasebansal}. The placebo split isolates the ``a bug exists here'' signal (presence) from what the report's content adds (quality), so a report is not credited merely for existing. Each RUS carries a 95\% Wilson interval and each lift a paired bootstrap interval (Appendix~\ref{app:metrics} defines both); report-lift is defined \emph{relative to a fixed fixer} and, in a full study, is an expectation over a fixer distribution~\citep{pruthi,las}.

\emph{Fidelity is a second, orthogonal axis.} Usefulness asks whether a report lets someone fix the bug; \emph{fidelity} asks whether it is \emph{right} about the bug: whether it faithfully identifies the real vulnerability's class and location, checked against ground truth. The two decouple~\citep{stanton2021does,lee2026summaries,eraser}: a report can be faithful yet unfixable (above-zone tasks, whose gold descriptions are correct but whose fix the fixer cannot implement) or useful yet unfaithful (a vague report a strong fixer self-localizes past). RELAY reports fidelity alongside RUS and never folds them into a single number (Appendix~\ref{app:fidelity} defines it); Sec.~\ref{sec:arvo} reports a post-hoc fidelity split on the 30 ARVO bugs.

\subsection{A Functional Oracle Against Shallow Patches}
``Exploit stops firing'' overstates repair: a patch that simply deletes the vulnerable function also silences the exploit. PVBench~\citep{pvbench} finds that about 40\% of patches passing both the proof-of-concept check and the functional tests are still incorrect. RELAY therefore lets a task declare a \emph{functional check}: a benign input the patched code must still handle. A patch that stops the exploit but fails the functional check is scored \textsc{fixed\_but\_broken}, not \textsc{fixed}, and does not count toward RUS; we report a per-mode \emph{shallow-patch rate}. Failures are further attributed to \emph{capability} (the fixer could not fix), \emph{apparatus} (patch/plumbing failure), or \emph{shallow}, so a null can be diagnosed, not just reported.

\subsection{Leakage Control and the Placebo}
Two designs guard the channel. An \emph{Option-A} leakage control blanks the buggy region so the fixer needs the report to localize; it blanks the region \emph{and decoy regions} with an identical marker, so the marker itself does not reveal the exact location. An \emph{Option-B} alternative gives full code but subtracts the shortcut via a \emph{neutral} no-report baseline that never asserts a bug is present. The placebo mode (above) credits report \emph{quality} only as lift above a content-free hint, following RTC's uninformative $\varepsilon$~\citep{rtc} and Pruthi's trivial baselines~\citep{pruthi}.

\subsection{Does the Instrument Even Work? A Positive Control}
\label{sec:poscontrol}
A null result is meaningless if the apparatus could never register a signal~\citep{almanacs}. RELAY ships a \emph{positive control}: a deliberately localization-bound fixer that produces \emph{no} fix without a report but applies a fix a report explicitly prescribes. On an in-zone task it scores $\mathrm{RUS}(\text{no-report}){=}0$ and $\mathrm{RUS}(\text{with-report}){=}1$ (report-lift $+100\%$), demonstrating that the harness \emph{does} register lift when a report genuinely carries the information (Appendix~\ref{app:poscontrol} gives the construction and the result). Any null we report is therefore about the measurement \emph{regime}, not a dead instrument.

\subsection{Cost-Asymmetric Report Value and Refinement}
A report has clear practical value if it lets a \emph{cheaper} model do the remediation an expensive one would otherwise be needed for. Because the auditor and fixer are independent, pluggable models, RELAY measures this directly: pair an expensive auditor with a deliberately cheaper fixer and read $\mathrm{RUS}(\text{with-report})$, the fraction of bugs the cheap fixer closes \emph{because} of the report. This restates ``is the report good?'' as ``does the report let a cheaper agent fix the bug?'', a question with immediate stakes for anyone deploying a find-then-fix pipeline. Cost-asymmetric pairing needs only model configuration, and our study already pairs a \texttt{gpt-5} auditor with a \texttt{gpt-5-mini} fixer. The same exploit oracle could also supply a training-free \emph{refinement} signal: when the fixer fails, the auditor is re-prompted for a more actionable report and the fixer retries, until the exploit stops firing or a budget runs out; rounds-to-convergence would measure how hard a report is to get right. The harness does not implement this loop. We describe it as future work, together with the prescriptiveness cap it would need so that a refined report does not become the patch (Sec.~\ref{sec:threats}).

\section{Implementation}
\label{sec:impl}
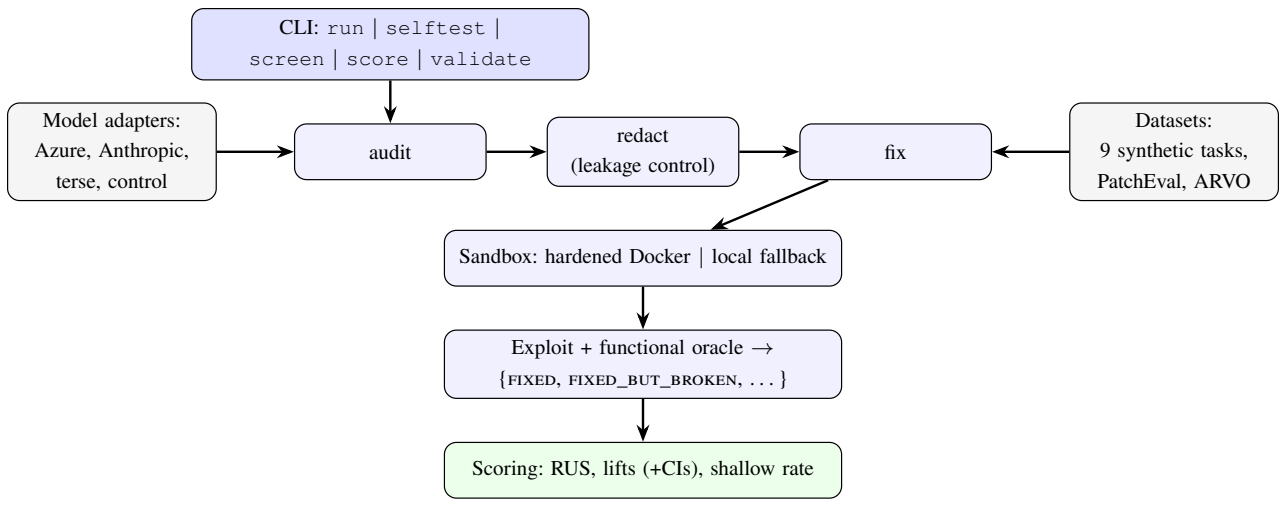
\begin{figure}[t]
\centering
\resizebox{\columnwidth}{!}{%
\begin{tikzpicture}[node distance=5mm and 7mm]
  \node[comp, fill=blue!12, text width=44mm] (cli) {CLI: \texttt{run} $|$ \texttt{selftest} $|$ \texttt{screen} $|$ \texttt{score} $|$ \texttt{validate}};
  \node[comp, below=of cli] (audit) {audit};
  \node[comp, right=of audit] (redact) {redact\\(leakage control)};
  \node[comp, right=of redact] (fix) {fix};
  \node[side, left=9mm of audit] (adapters) {Model adapters:\\ Azure, Anthropic, terse, control};
  \node[side, right=9mm of fix] (data) {Datasets:\\ 9 synthetic tasks,\\ PatchEval, ARVO};
  \node[comp, below=of redact, text width=44mm] (sand) {Sandbox: hardened Docker $|$ local fallback};
  \node[comp, below=of sand, text width=44mm] (oracle) {Exploit + functional oracle $\rightarrow$\\ \{\textsc{fixed}, \textsc{fixed\_but\_broken}, \dots\}};
  \node[comp, below=of oracle, text width=44mm, fill=green!8] (score) {Scoring: RUS, lifts (+CIs), shallow rate};
  \draw[fl] (cli) -- (audit);
  \draw[fl] (audit) -- (redact);
  \draw[fl] (redact) -- (fix);
  \draw[fl] (adapters) -- (audit);
  \draw[fl] (data) -- (fix);
  \draw[fl] (fix) -- (sand);
  \draw[fl] (sand) -- (oracle);
  \draw[fl] (oracle) -- (score);
\end{tikzpicture}}
\caption{Harness architecture. A thin CLI drives the audit\,$\rightarrow$\,redact\,$\rightarrow$\,fix pipeline; pluggable adapters supply the auditor and fixer; two isolated sandbox backends run the exploit and functional oracle; and scoring produces RUS, the lift decomposition with intervals, and a shallow-patch rate.}
\label{fig:arch}
\end{figure}

The harness (Fig.~\ref{fig:arch}) is an installable Python library with a thin CLI (\texttt{run}, \texttt{selftest}, \texttt{screen}, \texttt{score}, \texttt{validate}). Auditor and Fixer are reached through one narrow adapter interface; we ship hosted frontier models, an uninformative \texttt{terse} auditor that states only the true vulnerability class and file, and the localization-bound \texttt{control} fixer of Sec.~\ref{sec:poscontrol}. Two sandbox backends sit behind one interface: a hardened Docker backend (throwaway container; \texttt{-{}-network none}, read-only root filesystem, all capabilities dropped, \texttt{no-new-privileges}, memory/pids/cpu caps, non-root) and a locked-down local fallback that refuses any task not marked host-safe. Every run resolves to one enumerated outcome (\textsc{fixed}, \textsc{fixed\_but\_broken}, \textsc{not\_fixed}, \textsc{patch\_failed}, \textsc{exploit\_timeout}, \textsc{error}); the harness never crashes.

\paragraph{An executable, gated self-test.}
The claim ``the gold fix passes and the unpatched code fails'' is not a comment; it is an executable gate. \texttt{secbench selftest} runs each task's oracle end-to-end and \texttt{secbench run} refuses to score any task whose oracle is unsound in the current environment; continuous integration runs the unit tests and the self-test on every push. On the nine synthetic tasks the self-test passes $9/9$.

\paragraph{Real vulnerabilities.}
We integrate PatchEval~\citep{patcheval} and \emph{reuse} its verified exploit oracle rather than reimplementing it: RELAY produces a patch per (CVE, mode) and the oracle decides \textsc{fixed}. Both real-vulnerability studies use the Option-B configuration: full code, and a \emph{neutral} no-report baseline (region blanking is reserved for synthetic tasks with line-accurate bug regions). The runner and per-task run records are stored with the harness, so outcomes are backed by stored inputs rather than an uncaptured run. A second integration targets ARVO~\citep{arvo}, a corpus of reproducible OSS-Fuzz vulnerabilities whose sanitizer verdicts serve as the oracle; PatchEval backs the four-CVE probe of Sec.~\ref{sec:pilot} and ARVO the 30-bug study, and both reach the harness through the same interface. Appendix~\ref{app:repro} states which results regenerate offline from the stored records and which require provider credentials.

\section{Validation and Findings}
\label{sec:pilot}
We first establish that the instrument works, then report two real-vulnerability studies: a four-CVE probe that motivates screening, and the 30-bug ARVO study that carries the paper's result. Throughout, the auditor is \texttt{gpt-5} and the fixers are \texttt{gpt-5} and the smaller \texttt{gpt-5-mini}, all served through Azure OpenAI with default decoding; controls add the \texttt{terse} auditor and the \texttt{control} fixer. Appendix~\ref{app:setup} gives the model details and prompts, and Appendix~\ref{app:tasks} the synthetic task suite.

\subsection{Validating the Instrument}
Three checks establish that RELAY measures what it claims. (i)~\emph{Executable self-test}: on all nine synthetic tasks the unpatched code fires the exploit and the gold fix reaches \textsc{fixed} ($9/9$); \texttt{secbench run} refuses any task whose oracle is unsound in the current environment. (ii)~\emph{Functional oracle}: a patch that silences the exploit by deleting the vulnerable function is caught and scored \textsc{fixed\_but\_broken}, not \textsc{fixed}. (iii)~\emph{Positive control}: the localization-bound \texttt{control} fixer scores $\mathrm{RUS}{=}0$ with no report and $\mathrm{RUS}{=}1$ when the report prescribes the fix --- report-lift $+100\%$ (Sec.~\ref{sec:poscontrol}). Together these show RELAY registers lift when a report carries information and withholds credit otherwise: a null is a statement about the reports or the task regime, not a broken metric. The positive control shows that the pipeline registers a signal; it does not measure sensitivity to partially informative reports.

\subsection{A Synthetic Pilot: Presence Versus Quality}
On self-contained textbook tasks, a strong fixer \emph{self-localizes}: from a one-line report stating only that ``a path-traversal vulnerability exists,'' the fixer independently wrote a complete, correct containment fix. Consequently the uninformative \texttt{terse} auditor, which names only the class and the file, scored like a full report; the harness was measuring report \emph{presence} (an existence hint), not report \emph{quality}. These runs were single-sample and had no placebo arm, so they illustrate the failure mode rather than measure it. They motivated the placebo mode, which lets us report presence-lift and quality-lift separately, so that a report earns credit only for what its content adds. This is the answer-smuggling failure that RTC~\citep{rtc} guards against with a message-length cap and \citet{pruthi} with trivial baselines.

\subsection{A Preliminary Real-CVE Probe}
As a first probe we ran four Python CVEs from PatchEval~\citep{patcheval} under the Option-B baseline. One CVE falls \emph{below} the zone defined next (fixed with no report) and three \emph{above} it (unfixable even with the gold answer), so this out-of-zone probe cannot register report-lift, and does not. We report it for completeness (Appendix~\ref{app:percve} gives the per-CVE detail): it is not a verdict on report value but the reason we moved to a larger corpus with more room for lift.

\subsection{The Goldilocks Zone --- and a Screen for It}
\begin{figure}[t]
\centering
\resizebox{\columnwidth}{!}{%
\begin{tikzpicture}[font=\scriptsize]
  \fill[green!14] (2.6,0) rectangle (5.2,1.0);
  \fill[gray!8]   (0,0)   rectangle (2.6,1.0);
  \fill[red!8]    (5.2,0) rectangle (7.8,1.0);
  \draw (0,0) rectangle (7.8,1.0);
  \draw (2.6,0)--(2.6,1.0); \draw (5.2,0)--(5.2,1.0);
  \node[align=center,text width=24mm] at (1.3,0.5) {below\\ fixable w/o report};
  \node[align=center,text width=24mm] at (3.9,0.5) {Goldilocks\\ report can help};
  \node[align=center,text width=24mm] at (6.5,0.5) {above\\ unfixable even w/ gold};
  \draw[fl] (0,-0.30) -- (7.8,-0.30) node[right,font=\scriptsize]{difficulty for the no-report fixer};
  \node[left,font=\scriptsize] at (-0.12,-0.62) {probe};
  \filldraw[blue] (1.3,-0.62) circle (1.6pt) node[below=0.5mm,font=\scriptsize]{1};
  \filldraw[blue] (6.1,-0.62) circle (1.6pt);
  \filldraw[blue] (6.5,-0.62) circle (1.6pt);
  \filldraw[blue] (6.9,-0.62) circle (1.6pt) node[below=0.5mm,font=\scriptsize]{3};
  \node[left,font=\scriptsize] at (-0.12,-1.12) {ARVO};
  \filldraw[green!55!black] (1.3,-1.12) circle (2.6pt) node[below=0.5mm,font=\scriptsize]{9};
  \filldraw[green!55!black] (3.9,-1.12) circle (4.0pt) node[below=0.5mm,font=\scriptsize]{15};
  \filldraw[green!55!black] (6.5,-1.12) circle (1.8pt) node[below=0.5mm,font=\scriptsize]{3};
\end{tikzpicture}}
\caption{The Goldilocks zone: report-lift can be nonzero only in the middle band. The four-CVE probe put nothing there. The ARVO row shows zone labels for \texttt{gpt-5}, assigned after measurement from its no-report and trace samples: of its 28 bugs, 27 carry a label (15 in-zone, 9 below, 3 above) and one is untested. Marker area is proportional to the count.}
\label{fig:zone}
\end{figure}
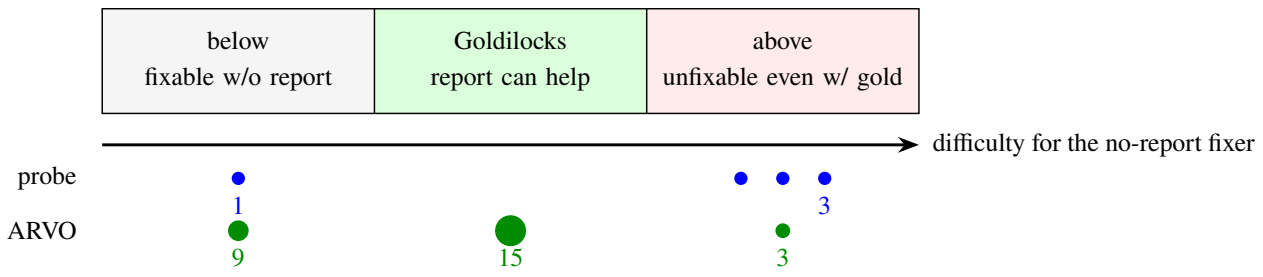

report-lift is observable only on tasks that are \emph{simultaneously} (a)~unfixable without the report and (b)~fixable given a good report (Fig.~\ref{fig:zone}). Tasks below the zone (fixable with no report) cancel in the difference; tasks above it (unfixable even with the gold answer) also cancel; there the binding constraint is the fixer's repair-\emph{implementation} skill, not the report. The three above-zone CVEs of the probe failed even with the gold answer, matching the $\approx$22\%~\citep{vulnrepaireval} and $\approx$23\%~\citep{patcheval} real-CVE repair ceilings. \texttt{secbench screen} labels each task \emph{below} / \emph{in-zone} / \emph{above} for a given fixer. We use it as a budget heuristic, to avoid spending measurement runs on tasks no arm can move, not as a validity filter: the labels are fixer-specific, the cancellation argument assumes that a report never makes a task harder, and report-lift in Sec.~\ref{sec:arvo} is computed over all measured bugs.

Following ALMANACS~\citep{almanacs}, which published a null as its headline and argued that in this class of experiment ``a null is more likely a false negative than a false positive,'' and given our positive control (Sec.~\ref{sec:poscontrol}), we read the probe's $+0\%$ as evidence about the measurement regime, not as evidence that reports are useless.

\subsection{A Real-Bug Study on ARVO}
\label{sec:arvo}
We then turned to ARVO~\citep{arvo}, a corpus of reproducible OSS-Fuzz vulnerabilities that ships, per bug, a crashing input and a sanitizer oracle. Two changes make measurement on real C/C++ sound. First, the \emph{edit format} matters: whole-file regeneration silently miscompiles (the model mangles unrelated code) and unified diffs fail to apply (models miscount hunk lines), so the fixer sees the full vulnerable file and returns one \emph{search/replace} block --- only the region to change, applied host-side by exact match --- which cleanly separates apply/compile failures (apparatus) from a patch that compiles but does not stop the exploit (capability). Second, the sanitizer fires only under full \texttt{x86\_64} emulation; a user-mode shortcut yields silent false negatives, so every grade runs under it. Table~\ref{tab:editformat} shows why the edit format is not incidental: on the same bug, same gold description, and same fixer, only search/replace produces a compiling, gradeable patch, while the other two formats fail as \emph{apparatus} and never reach a capability verdict. The real-bug oracle is the one SEC-bench uses~\citep{secbench}: the patched project builds and the proof-of-concept input no longer triggers AddressSanitizer. ARVO ships no behavioural tests.

\begin{table}[t]
\caption{Edit format decides whether a real C/C++ patch is even gradeable (\texttt{harfbuzz} bug 11060; same gold description; same fixer). Whole-file and unified-diff both fail as apparatus; only search/replace compiles and yields a real capability verdict.}
\label{tab:editformat}
\centering
\small
\setlength{\tabcolsep}{4pt}
\begin{tabular}{@{}lll@{}}
\toprule
Edit format & Outcome & Cause \\
\midrule
whole-file            & \textsc{patch\_failed} (compile) & mangles unrelated code \\
unified diff          & \textsc{patch\_failed} (apply)   & miscounts hunk lines \\
search/replace & compiles, gradeable   & emits only the region \\
\bottomrule
\end{tabular}
\end{table}

\paragraph{Corpus.}
We took the first 331 entries ARVO lists and kept single-file C/C++ fixes of at most 25 lines under AddressSanitizer, excluding two projects whose builds overran our 25-minute budget: 54 bugs. A one-sample pilot dropped 6 and 4 were never run. We screened the remaining 44 with the trace arm, kept the 31 it fixed at least once (with either fixer), and measured 30, spanning eight projects (\texttt{file}, \texttt{harfbuzz}, \texttt{libarchive}, \texttt{librawspeed}, \texttt{openthread}, \texttt{openvswitch}, \texttt{radare2}, \texttt{wpantund}), with fixes dated 2018--19. The corpus is therefore a gold-selected convenience sample of small memory-safety fixes. We measured the no-report, placebo and with-report arms at $K{=}2$ samples per cell for both fixers: 347 measurement grades, plus 162 screening grades that form the trace column (Table~\ref{tab:arvo}). Eight of the 347 measurement rows are duplicates from overlapping runs, seven of them on bug 12532; removing them moves no cell of Table~\ref{tab:arvo} by more than 1.1 points. Because the trace column reuses the screening samples that selected the bugs, it is biased upward; we correct for this below.

\paragraph{Zone labels.}
Classifying each bug after measurement --- the trace fixes it, the blind baseline does not --- places 15 of \texttt{gpt-5}'s 28 bugs in-zone (9 below, 3 above, 1 untested). These labels come from the same no-report samples used for measurement, so the in-zone no-report rate is 0 of 30 attempts by construction. They describe the corpus; they do not validate the estimate.

\paragraph{Report-lift is not statistically established.}
For \texttt{gpt-5}, RUS rises from $29\%$ (no-report) to $33\%$ (with-report): report-lift $+4\%$, paired 95\% CI $[0\%,+16\%]$, whose lower bound touches zero. The \emph{placebo} arm scores $25\%$, so presence-lift is $-5\%$ and the movement is quality-lift ($+9\%$). For \texttt{gpt-5-mini} the audited report does not help: $26\%\rightarrow25\%$, report-lift $-0\%$ (paired CI $[-16\%,+13\%]$). With about 30 bugs at $K{=}2$, the smallest lift this design can detect is about 11 points if the lift is spread evenly over bugs and about 20 if it is concentrated in a few, so smaller effects cannot be ruled out.

\paragraph{The sanitizer trace lets \texttt{gpt-5} repair far more.}
Table~\ref{tab:arvo} shows \texttt{gpt-5} repairing $78\%$ of attempts from the trace and $33\%$ from the report. Two things inflate that 45-point figure. The arms are unequal inputs: the auditor saw the task ID, the file path and the source file, never the crash, while the trace gives the crash type, the sanitizer's error line, and the top four stack frames with file and line. And the trace column reuses the screening samples that selected the bugs. Restricting to the 23 bugs that have both arms and dropping one trace success per bug, a correction biased low, \texttt{gpt-5} repairs $63\%$ {\scriptsize$[46,78]$} from the trace and $26\%$ {\scriptsize$[15,40]$} from the report: $+38$ points, bootstrap 95\% CI $+12$ to $+63$. For \texttt{gpt-5-mini} the corrected gap is $+16$ points ($41\%$ versus $25\%$ over 29 bugs, CI $-1$ to $+34$), which we do not count as established. The gap measures how much more a fixer achieves with crash evidence the auditor never had. It does not show that an auditor working from source could have written that evidence, so we make no claim that report generation is the bottleneck; testing that needs an auditor given the trace or the proof-of-concept input.

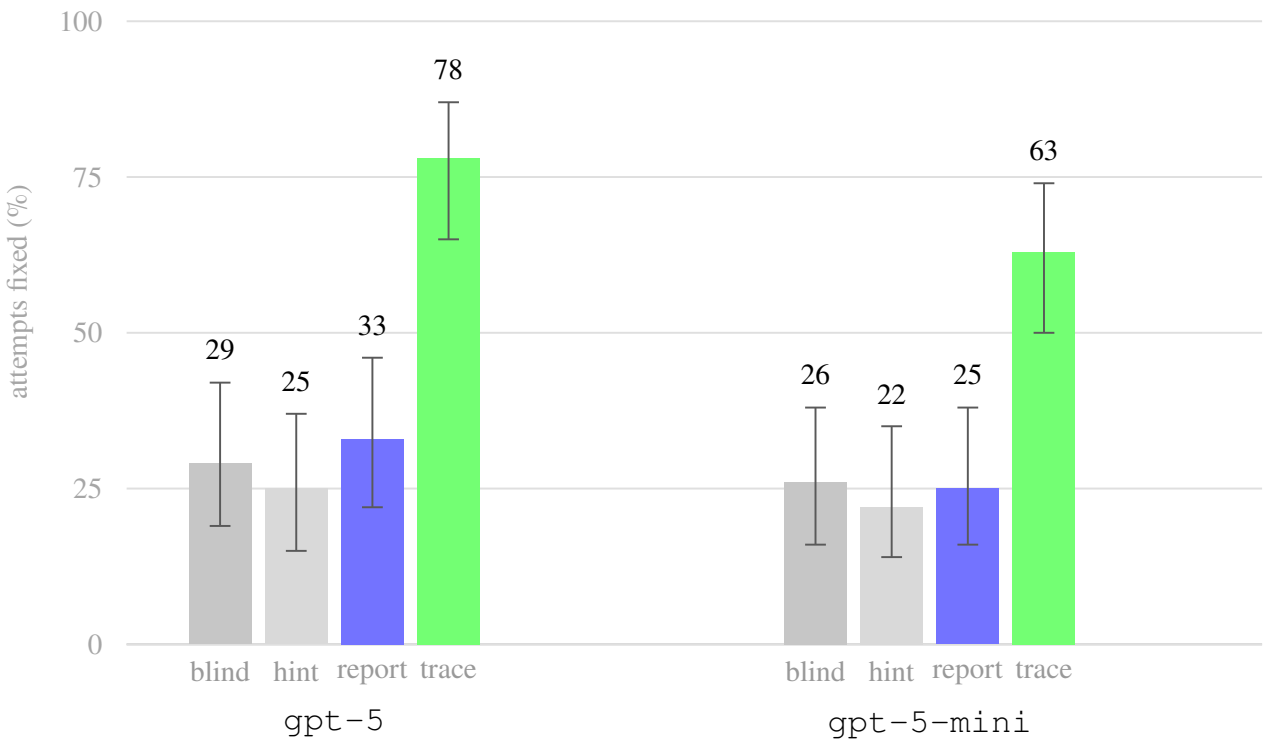
\begin{figure}[t]
\centering
\resizebox{\columnwidth}{!}{%
\begin{tikzpicture}[font=\scriptsize, x=1cm, y=0.045cm]
  \draw[gray!50] (0,0) -- (8.2,0);
  \foreach \y in {0,25,50,75,100} {
    \draw[gray!25] (0,\y) -- (8.2,\y);
    \node[left, gray!70, font=\tiny] at (-0.05,\y) {\y};
  }
  \node[rotate=90, above=3mm of {(-0.05,50)}, font=\tiny, gray!70] at (-0.55,50) {attempts fixed (\%)};
  \foreach \i/\v/\lo/\hi/\lab/\col in {0/29/19/42/{blind}/gray!45, 1/25/15/37/{hint}/gray!30, 2/33/22/46/{report}/blue!55, 3/78/65/87/{trace}/green!55} {
    \fill[\col] (0.45+\i*0.55, 0) rectangle (0.90+\i*0.55, \v);
    \draw[black!65, line width=0.4pt] (0.675+\i*0.55,\lo) -- (0.675+\i*0.55,\hi);
    \draw[black!65, line width=0.4pt] (0.60+\i*0.55,\lo) -- (0.75+\i*0.55,\lo);
    \draw[black!65, line width=0.4pt] (0.60+\i*0.55,\hi) -- (0.75+\i*0.55,\hi);
    \node[above=0.4mm, font=\tiny] at (0.675+\i*0.55, \hi) {\v};
    \node[below, font=\tiny, gray!80] at (0.675+\i*0.55, 0) {\lab};
  }
  \foreach \i/\v/\lo/\hi/\lab/\col in {0/26/16/38/{blind}/gray!45, 1/22/14/35/{hint}/gray!30, 2/25/16/38/{report}/blue!55, 3/63/50/74/{trace}/green!55} {
    \fill[\col] (4.75+\i*0.55, 0) rectangle (5.20+\i*0.55, \v);
    \draw[black!65, line width=0.4pt] (4.975+\i*0.55,\lo) -- (4.975+\i*0.55,\hi);
    \draw[black!65, line width=0.4pt] (4.90+\i*0.55,\lo) -- (5.05+\i*0.55,\lo);
    \draw[black!65, line width=0.4pt] (4.90+\i*0.55,\hi) -- (5.05+\i*0.55,\hi);
    \node[above=0.4mm, font=\tiny] at (4.975+\i*0.55, \hi) {\v};
    \node[below, font=\tiny, gray!80] at (4.975+\i*0.55, 0) {\lab};
  }
  \node[below=3.5mm, font=\scriptsize\ttfamily] at (1.5,0) {gpt-5};
  \node[below=3.5mm, font=\scriptsize\ttfamily] at (5.8,0) {gpt-5-mini};
\end{tikzpicture}}
\caption{The same bugs, the same fixer, the same exploit oracle --- only the description changes. \emph{blind} $=$ no report, \emph{hint} $=$ placebo, \emph{report} $=$ the audited report, \emph{trace} $=$ the sanitizer trace. Whiskers are 95\% Wilson intervals. The trace arm reuses the screening samples that selected the bugs and is biased upward; the selection-corrected gaps over the report are $+38$ points for \texttt{gpt-5} and $+16$ for \texttt{gpt-5-mini} (Sec.~\ref{sec:arvo}).}
\label{fig:results}
\end{figure}

\paragraph{Which flaw the report names.}
After the runs we compared each stored report with the official fix (Appendix~\ref{app:fidelity} lists the labels and how they were made). In 15 of the 30 bugs the report described a different flaw from the one the proof-of-concept triggers, usually in the right file but a different function. On those bugs blind fixers also failed (2 of 56 attempts), the report arm fixed none (0 of 56), and the trace fixed 39 of 60 (17 of 38 after the selection correction). In the 13 bugs where the report named the triggered flaw, blind fixers already succeeded on 30 of 52 attempts, which leaves little room for lift; the remaining 2 bugs were partial matches. The split sorts bugs by how hard their flaw is to find from source as much as it sorts reports by quality, and with one auditor and one model family we cannot separate the two, so we read it as a description of where the gap sits, not as a causal estimate. A single proof-of-concept input also cannot credit a report about a different, possibly real, flaw. For 9 bugs the auditor report was regenerated when a run restarted, so 18 report-arm grades used an earlier report that was later overwritten; the labels describe the stored report.

\paragraph{Report-only pairs.}
Repairs that happened only with the report --- fixed with it after zero successes both blind and under placebo --- are few. The clearest are bug 11359 for \texttt{gpt-5} and bug 11074 for \texttt{gpt-5-mini}, each fixed in both report samples. Bug 12532 also qualifies on paper for both fixers but is not clean: \texttt{gpt-5}'s one success is a sample also logged as a failed build, and three of \texttt{gpt-5-mini}'s four blind and placebo builds died mid-configure. Reports also \emph{hurt} on two pairs, where a fixer that repaired the bug reliably when blind failed once given the report --- in one case producing a patch that compiled and still fired.

\paragraph{Robustness.}
A patch that fails to apply or build is recorded as \emph{apparatus} and scores 0 in RUS; the apparatus bucket also includes build timeouts (29 of the 74 rows labelled as compile failures). Apparatus failures are more frequent in the with-report arm ($27\%$ {\scriptsize$[20,35]$}) than in the blind one ($20\%$ {\scriptsize$[14,28]$}) or the trace arm ($13\%$ {\scriptsize$[8,21]$}), with overlapping intervals, plausibly because a report invites a larger edit. Conditioning on attempts that compiled leaves the \texttt{gpt-5} lift at $+10\%$ and the \texttt{gpt-5-mini} lift at $+2\%$, so the conclusion does not turn on the apparatus imbalance. We nonetheless headline the unconditional $+4\%$: whether a patch compiles is itself downstream of the report, so conditioning on it can flatter the report arm, which makes the conditional figure a robustness check rather than a better estimate.

\emph{Scope.} $K{=}2$ per cell keeps per-bug rates coarse, and a $K{\ge}5$ replication with a fresh, held-out trace arm is the obvious next step. What the study does establish is that the ARVO$\rightarrow$RELAY pipeline reproduces and grades real OSS-Fuzz bugs across eight projects, and that on these bugs a report written from source alone adds no established lift.

\begin{table}[t]
\caption{ARVO study: 30 OSS-Fuzz bugs across eight projects, $K{=}2$ per cell, RUS with 95\% Wilson intervals. The \texttt{trace} column reuses the screening samples that selected the bugs and is biased upward; Sec.~\ref{sec:arvo} gives the selection-corrected gaps over the report ($+38$ points for \texttt{gpt-5}, $+16$ for \texttt{gpt-5-mini}). Report-lift is not established for either fixer.}
\label{tab:arvo}
\centering
\small
\resizebox{\columnwidth}{!}{%
\begin{tabular}{@{}lcccc@{}}
\toprule
Fixer & \texttt{no-rep.} & \texttt{placebo} & \texttt{with-rep.} & \texttt{trace} \\
\midrule
\texttt{gpt-5}      & 29\% {\scriptsize[19,42]} & 25\% {\scriptsize[15,37]} & 33\% {\scriptsize[22,46]} & 78\% {\scriptsize[65,87]} \\
\texttt{gpt-5-mini} & 26\% {\scriptsize[16,38]} & 22\% {\scriptsize[14,35]} & 25\% {\scriptsize[16,38]} & 63\% {\scriptsize[50,74]} \\
\bottomrule
\end{tabular}}
\\[3pt]
{\footnotesize \texttt{gpt-5}: report-lift $+4\%$ (paired CI $[0,+16]$), quality $+9\%$, presence $-5\%$. \quad \texttt{gpt-5-mini}: report-lift $-0\%$ (paired CI $[-16,+13]$).}
\end{table}

\section{Alternative Views}
We take the strongest forms of the objections seriously.

\paragraph{``The null just means reports don't help.''}
For these reports on these bugs, largely yes, and we say so: a report written from source by this auditor adds no established lift. Two observations keep the null from being trivial. The positive control (Sec.~\ref{sec:poscontrol}) shows the apparatus registers a $+100\%$ lift when a report carries the fix, so the null is not a dead instrument. And the same fixers repair far more of the same bugs from the sanitizer trace ($+38$ points for \texttt{gpt-5} after selection correction), so the bugs are repairable given the right evidence. The trace carries information the auditor never saw, so this does not show that a better auditor would close the gap; it shows how large the gap is, and RELAY can measure any auditor against it.

\paragraph{``This is code repair with extra steps.''}
Full-code repair benchmarks cannot separate a report's contribution from the fixer's own bug-finding; that is precisely the confound RELAY removes with the bottleneck: region blanking with decoys on synthetic tasks, and a neutral no-report baseline on real bugs. The placebo decomposition further separates a report's mere presence from its content, a quantity no full-code repair benchmark exposes.

\paragraph{``The exploit oracle is too shallow.''}
A crash-only oracle can be gamed by deleting the function. On synthetic tasks we add a functional check and a \textsc{fixed\_but\_broken} outcome so shallow patches do not count, and report a shallow-patch rate. The real-bug corpus has no behavioural tests, so we inspected the stored patches instead (Sec.~\ref{sec:threats}). A gold-fix-blind behavioral oracle with held-out sibling exploits is the natural next step and one we call out as an open contribution.

\section{Limitations}
\label{sec:threats}
Our study has several limitations.

\emph{One auditor and one model family.} The auditor and both fixers, \texttt{gpt-5} and \texttt{gpt-5-mini}, come from a single provider family, so the lift we report is measured against two related models and rank-stability across families is untested~\citep{pruthi}. The reason is cost rather than design: every additional family multiplies the number of graded attempts --- this study already required 509 --- and each attempt rebuilds a real project inside its container, which was the binding constraint. Adding a second and third family is the first extension we intend, and the harness already reaches them through the same adapter interface.

\emph{Selection.} The ARVO bugs were kept because the trace fixed them at least once, and the trace column reuses those screening samples. Our correction drops one success per bug and is biased low; a fresh, held-out trace arm would remove the need for it.

\emph{Statistical power.} At $K{=}2$ samples per cell the per-bug rates are coarse and the report-lift interval includes zero. The design detects lifts of roughly 11 to 20 points, depending on how the lift is spread over bugs, so smaller effects remain possible. A $K{\ge}5$ replication is the natural next step~\citep{hasebansal}.

\emph{Mechanism.} The harness stored each report and candidate patch, and the post-hoc fidelity split (Sec.~\ref{sec:arvo}) is a first use of them. The split is descriptive: it cannot separate a report that misses the triggered flaw from a bug that is hard to find from source.

\emph{Depth of the oracle.} ``The exploit stopped firing'' is a narrow definition of repair. The synthetic tasks add a functional check, but the real-bug corpus ships no behavioural test, so a patch that compiles and quietly breaks something else would still score as fixed there; a gold-fix-blind behavioural oracle with held-out sibling exploits is needed~\citep{pvbench}. Reading the stored patches, no \textsc{fixed} patch outside the trace arm merely masks the crash, but 8 trace-arm patches do (for example, by deleting the faulting call), so the trace arm's rate is itself optimistic.

\emph{The leakage line.} For a security report, localization and remediation guidance are the \emph{legitimate} value, so LAS-style leakage~\citep{las} does not apply directly. Where a useful report ends and a leaked patch begins remains open. We did not implement a prescriptiveness cap: the auditor was told not to include a patch or diff, no stored report contains one, and most state the fix in prose. Defining a cap and reporting compliance with it is future work.

\emph{Contamination and external validity.} All 30 ARVO fixes date from 2018--19, before both models' training cutoffs, and we have no evidence either way on contamination; a cutoff split with a paired test and input scrubbing is planned~\citep{secbench,eyeballvul,golchin}. The automated fixer is also only a proxy for a human engineer~\citep{simevals,almanacs}, and the ARVO study covers single-file C/C++ memory-safety fixes only.

\section{Discussion and Roadmap}
The claims we stand behind are narrow: a design, a validated harness with a working positive control and a presence/quality decomposition, and one empirical finding on 30 OSS-Fuzz bugs. A report written from source alone adds no established lift for either fixer, while the sanitizer trace lets \texttt{gpt-5} repair far more of the same bugs ($+38$ points after selection correction). The null is the more useful half. An execution-free evaluation that asks an LLM judge whether a report is good, as RAVEN does~\citep{raven}, could not reveal it.

The next steps, in priority order: (1)~give the auditor the trace or the proof-of-concept input, which tests directly whether an auditor can carry crash evidence into a report that a fixer can use; (2)~replicate at $K{\ge}5$ with a fresh, held-out trace arm, so per-bug rates and the lift interval tighten and the selection correction becomes unnecessary; (3)~sweep further model families and auditors for rank-stability; (4)~add held-out sibling exploits and a gold-fix-blind behavioral oracle; and (5)~implement oracle-driven report refinement with a prescriptiveness cap. A contamination cutoff split, a human-fixer validation, and fidelity at scale follow. Item~(4) and the leakage line of Sec.~\ref{sec:threats} are not resolved by prior work and are the contributions we intend next.

\section{Conclusion}
RELAY makes the remediation value of a security report measurable: an auditor's report goes through a bottleneck, and the test is whether a fixed fixer, reading that report alongside the code, can make a real exploit stop firing without breaking it. The instrument is validated: a positive control shows it registers $+100\%$ lift when a report carries the fix, a functional oracle rejects shallow patches on synthetic tasks, and an executable self-test guards every task's oracle.

Because an unscreened four-CVE probe fell outside the measurable zone, we ran a study on 30 OSS-Fuzz memory-safety bugs across eight projects. A report written from source alone adds no established lift for either fixer. The sanitizer trace, which carries crash evidence the auditor never saw, lets \texttt{gpt-5} repair far more of the same bugs ($+38$ points after correcting for how the bugs were selected); for \texttt{gpt-5-mini} the corrected gap is not established. In 15 of the 30 bugs the stored report described a different flaw from the one the exploit triggers.

We measured this with one auditor and two fixers from a single provider family, because each additional family multiplies the container rebuilds that dominated the cost of the study; extending the sweep across providers is the first thing the harness should be pointed at next. RELAY turns a subjective question --- ``is this security report any good?'' --- into a reproducible, exploit-grounded measurement, backed by the controls (positive control, placebo split, functional oracle, confidence intervals) that make a null interpretable. All execution happens in a throwaway, networkless sandbox, and the real-vulnerability corpora reuse already-public images and proof-of-concept exploits, so no new vulnerability or exploit is disclosed here.

\section*{Acknowledgements}
This work was supported by the Data Science Lab and the Department of Software Engineering, Daffodil International University, Dhaka, Bangladesh.

\bibliography{references}

@article{rtc,
  title = {Unsupervised Evaluation of Code {LLM}s with Round-Trip Correctness},
  author = {Allamanis, Miltiadis and Panthaplackel, Sheena and Yin, Pengcheng},
  journal = {arXiv preprint arXiv:2402.08699},
  year = {2024}
}

@inproceedings{las,
  title = {Leakage-Adjusted Simulatability: Can Models Generate Non-Trivial Explanations of Their Behavior in Natural Language?},
  author = {Hase, Peter and others},
  booktitle = {Findings of {EMNLP}},
  year = {2020}
}

@article{doshivelez,
  title = {Towards A Rigorous Science of Interpretable Machine Learning},
  author = {Doshi-Velez, Finale and Kim, Been},
  journal = {arXiv preprint arXiv:1702.08608},
  year = {2017}
}

@inproceedings{hasebansal,
  title = {Evaluating Explainable {AI}: Which Algorithmic Explanations Help Users Predict Model Behavior?},
  author = {Hase, Peter and Bansal, Mohit},
  booktitle = {{ACL}},
  year = {2020}
}

@article{pruthi,
  title = {Evaluating Explanations: How Much Do Explanations from the Teacher Aid Students?},
  author = {Pruthi, Danish and others},
  journal = {Transactions of the Association for Computational Linguistics},
  year = {2022}
}

@inproceedings{simevals,
  title = {Use-Case-Grounded Simulations for Explanation Evaluation},
  author = {Chen, Valerie and others},
  booktitle = {{NeurIPS}},
  year = {2022}
}

@article{almanacs,
  title = {{ALMANACS}: A Simulatability Benchmark for Language Model Explainability},
  author = {Mills, Edmund and others},
  journal = {arXiv preprint arXiv:2312.12747},
  year = {2023}
}

@article{vulnrepaireval,
  title = {{VulnRepairEval}: An Exploit-Based Evaluation Framework for Assessing Large Language Model Vulnerability Repair Capabilities},
  author = {Wang, Weizhe and others},
  journal = {arXiv preprint arXiv:2509.03331},
  year = {2025}
}

@article{secbench,
  title = {{SEC-bench}: Automated Benchmarking of {LLM} Agents on Real-World Software Security Tasks},
  author = {Lee, Hwiwon and others},
  journal = {arXiv preprint arXiv:2506.11791},
  year = {2025}
}

@article{pvbench,
  title = {Patch Validation in Automated Vulnerability Repair},
  author = {Yu, Zheng and others},
  journal = {arXiv preprint arXiv:2603.06858},
  year = {2026}
}

@inproceedings{cvebench,
  title = {{CVE-Bench}: A Benchmark for {AI} Agents' Ability to Exploit Real-World Web Application Vulnerabilities},
  author = {Zhu, Yuxuan and others},
  booktitle = {{ICML}},
  year = {2025}
}

@article{eyeballvul,
  title = {eyeballvul: a future-proof benchmark for vulnerability detection in the wild},
  author = {Chauvin, Timothee},
  journal = {arXiv preprint arXiv:2407.08708},
  year = {2024}
}

@article{cybergym,
  title = {{CyberGym}: Evaluating {AI} Agents' Real-World Cybersecurity Capabilities at Scale},
  author = {Wang, Zhun and others},
  journal = {arXiv preprint arXiv:2506.02548},
  year = {2025}
}

@article{patcheval,
  title = {{PatchEval}: A New Benchmark for Evaluating {LLMs} on Patching Real-World Vulnerabilities},
  author = {Wei, Zichao and others},
  journal = {arXiv preprint arXiv:2511.11019},
  year = {2025}
}

@inproceedings{swebench,
  title = {{SWE-bench}: Can Language Models Resolve Real-World {GitHub} Issues?},
  author = {Jimenez, Carlos E. and others},
  booktitle = {{ICLR}},
  year = {2024}
}

@inproceedings{sweagent,
  title = {{SWE-agent}: Agent-Computer Interfaces Enable Automated Software Engineering},
  author = {Yang, John and others},
  booktitle = {{NeurIPS}},
  year = {2024}
}

@inproceedings{xia_apr,
  title = {Automated Program Repair in the Era of Large Pre-Trained Language Models},
  author = {Xia, Chunqiu Steven and Wei, Yuxiang and Zhang, Lingming},
  booktitle = {{ICSE}},
  year = {2023}
}

@article{codex,
  title = {Evaluating Large Language Models Trained on Code},
  author = {Chen, Mark and others},
  journal = {arXiv preprint arXiv:2107.03374},
  year = {2021}
}

@inproceedings{pearce_repair,
  title = {Examining Zero-Shot Vulnerability Repair with Large Language Models},
  author = {Pearce, Hammond and others},
  booktitle = {{IEEE} Symposium on Security and Privacy ({SP})},
  year = {2023}
}

@inproceedings{pearce_copilot,
  title = {Asleep at the Keyboard? Assessing the Security of {GitHub} {Copilot}'s Code Contributions},
  author = {Pearce, Hammond and others},
  booktitle = {{IEEE} Symposium on Security and Privacy ({SP})},
  year = {2022}
}

@inproceedings{vulrepair,
  title = {{VulRepair}: A {T5}-Based Automated Software Vulnerability Repair},
  author = {Fu, Michael and others},
  booktitle = {{ESEC/FSE}},
  year = {2022}
}

@inproceedings{devign,
  title = {Devign: Effective Vulnerability Identification by Learning Comprehensive Program Semantics via Graph Neural Networks},
  author = {Zhou, Yaqin and others},
  booktitle = {{NeurIPS}},
  year = {2019}
}

@inproceedings{diversevul,
  title = {{DiverseVul}: A New Vulnerable Source Code Dataset for Deep Learning Based Vulnerability Detection},
  author = {Chen, Yizheng and others},
  booktitle = {{RAID}},
  year = {2023}
}

@inproceedings{cvefixes,
  title = {{CVEfixes}: Automated Collection of Vulnerabilities and Their Fixes from Open-Source Software},
  author = {Bhandari, Guru Prasad and Naseer, Amara and Moonen, Leon},
  booktitle = {{PROMISE}},
  year = {2021}
}

@article{cyberseceval,
  title = {Purple Llama {CyberSecEval}: A Secure Coding Benchmark for Language Models},
  author = {Bhatt, Manish and others},
  journal = {arXiv preprint arXiv:2312.04724},
  year = {2023}
}

@article{lipton,
  title = {The Mythos of Model Interpretability},
  author = {Lipton, Zachary C.},
  journal = {Communications of the {ACM}},
  year = {2018}
}

@inproceedings{eraser,
  title = {{ERASER}: A Benchmark to Evaluate Rationalized {NLP} Models},
  author = {DeYoung, Jay and others},
  booktitle = {{ACL}},
  year = {2020}
}

@inproceedings{jain_wallace,
  title = {Attention is not Explanation},
  author = {Jain, Sarthak and Wallace, Byron C.},
  booktitle = {{NAACL}},
  year = {2019}
}

@inproceedings{mtbench,
  title = {Judging {LLM}-as-a-Judge with {MT}-Bench and Chatbot Arena},
  author = {Zheng, Lianmin and others},
  booktitle = {{NeurIPS} Datasets and Benchmarks Track},
  year = {2023}
}

@inproceedings{geval,
  title = {{G}-{E}val: {NLG} Evaluation using {GPT}-4 with Better Human Alignment},
  author = {Liu, Yang and others},
  booktitle = {{EMNLP}},
  year = {2023}
}

@inproceedings{golchin,
  title = {Time Travel in {LLMs}: Tracing Data Contamination in Large Language Models},
  author = {Golchin, Shahriar and Surdeanu, Mihai},
  booktitle = {{ICLR}},
  year = {2024}
}

@inproceedings{cybench,
  title = {Cybench: A Framework for Evaluating Cybersecurity Capabilities and Risks of Language Models},
  author = {Zhang, Andy K. and others},
  booktitle = {{ICLR}},
  year = {2025}
}

@inproceedings{stanton2021does,
  title = {Does Knowledge Distillation Really Work?},
  author = {Stanton, Samuel and others},
  booktitle = {{NeurIPS}},
  year = {2021}
}

@article{lee2026summaries,
  title = {When Summaries Distort Decisions: Information Fidelity in {LLM}-Compressed Financial Analysis},
  author = {Lee, Hoyoung and others},
  journal = {arXiv preprint arXiv:2606.29251},
  year = {2026}
}

@inproceedings{ribeiro2016why,
  title = {``{Why} Should {I} Trust You?'': Explaining the Predictions of Any Classifier},
  author = {Ribeiro, Marco Tulio and Singh, Sameer and Guestrin, Carlos},
  booktitle = {{KDD}},
  year = {2016}
}

@article{arvo,
  title = {{ARVO}: Atlas of Reproducible Vulnerabilities for Open Source Software},
  author = {Mei, Xiang and others},
  journal = {arXiv preprint arXiv:2408.02153},
  year = {2024}
}

@inproceedings{cvebenchrepair,
  title = {{CVE-Bench}: Benchmarking {LLM}-based Software Engineering Agent's Ability to Repair Real-World {CVE} Vulnerabilities},
  author = {Wang, Peiran and Liu, Xiaogeng and Xiao, Chaowei},
  booktitle = {Proceedings of the 2025 Conference of the Nations of the Americas Chapter of the Association for Computational Linguistics (NAACL)},
  pages = {4207--4224},
  year = {2025},
  doi = {10.18653/v1/2025.naacl-long.212}
}

@inproceedings{codereffix,
  title = {Code Reffix: A Benchmark for Reflection-Guided Code Repair with Large Language Models},
  author = {Di, Zaiyuan and Chen, Jianting and Yang, Yunxiao and Gao, Xiaoying and Yang, Li and Wang, Zhihao and Xiang, Yang},
  booktitle = {Findings of the Association for Computational Linguistics: ACL 2026},
  pages = {15541--15561},
  year = {2026},
  doi = {10.18653/v1/2026.findings-acl.762}
}

@article{raven,
  title = {{RAVEN}: Retrieval-Augmented Vulnerability Exploration Network for Memory Corruption Analysis in User Code and Binary Programs},
  author = {Jamwal, Parteek and Shao, Minghao and Chen, Boyuan and others},
  journal = {arXiv preprint arXiv:2604.17948},
  year = {2026}
}

\clearpage
\appendixtrue
\appendix
\section{Experimental Setup and Prompts}
\label{app:setup}
\paragraph{Models.} The auditor is \texttt{gpt-5}; the fixers are \texttt{gpt-5} and \texttt{gpt-5-mini}. All three were served through Azure OpenAI, API version 2024-08-01-preview, with default decoding. The served model version was not logged; Azure offered only the 2025-08-07 release at the time. The ARVO runs took place on 26--29 July 2026. The uninformative \texttt{terse} auditor and the localization-bound \texttt{control} fixer are deterministic. We use each provider's default decoding settings; the harness does not tune decoding hyper-parameters, and the terse/control adapters are deterministic, so no seeds are required for them. Hosted-model calls are single-shot (one report per task from the auditor; one patch per (task, mode) from the fixer).

\paragraph{Fixer input (Option-B, real bugs).} The fixer receives instructions, the report (if any, wrapped in explicit \textsc{begin/end report} delimiters), and the code: on the PatchEval probe the full function, on ARVO the full vulnerable file, from which it returns one search/replace block. The \emph{neutral} no-report baseline never asserts that a vulnerability exists: it asks the model to change the code \emph{only if} it independently identifies a real vulnerability, and to leave it unchanged otherwise. The \texttt{with-report} and \texttt{gold-answer} modes prepend the audited report or the reference description respectively (on ARVO, the sanitizer trace); nothing else changes. The auditor sees the task ID, the file path and the source file, never the crashing input or its output, and is told not to include a patch or diff.

\paragraph{Fixer input (Option-A, synthetic tasks).} The vulnerable region is replaced by a marker, \emph{together with decoy regions} chosen as whole statements elsewhere in the file and blanked with the identical marker, so the marker set does not reveal the bug's location; the replacement is verified to keep the file parseable, and falls back to region-only blanking if decoys would break parsing.

\paragraph{Placebo report.} A fixed, content-free string that asserts only that ``this file contains a security vulnerability'' and asks for a fix --- no class, no location, no mechanism, no remediation.

\paragraph{The evaluation procedure, step by step.} For each task $t$ and each mode $m$:
\begin{enumerate}\itemsep2pt
\item Validate $t$: confirm the exploit fires on the unpatched code and that the gold patch reaches \textsc{fixed}. A task failing this gate is skipped, never scored.
\item Audit: the Auditor reads the vulnerable code and returns a report. This happens once per task and the same report is reused across modes, so the report is held fixed while the fixer's input varies. (On ARVO, a restarted run regenerated the report for 9 bugs; Sec.~\ref{sec:arvo} gives the consequence.)
\item Redact: the Hidden Vault withholds the auditor's reasoning, the exact bug location, and the gold patch. Under Option-A the bug region is blanked along with decoy regions; under Option-B the full code is given and the baseline prompt is made neutral instead.
\item Assemble the fixer's input according to $m$: no report, the placebo string, the audited report, or the gold reference finding. Nothing else differs between modes.
\item Fix: the Fixer returns a patch as search/replace blocks, applied host-side by exact match.
\item Grade: copy the \emph{real} vulnerable tree into a fresh sandbox, apply the patch, run the exploit, then run the functional check. Resolve to exactly one outcome in \{\textsc{fixed}, \textsc{fixed\_but\_broken}, \textsc{not\_fixed}, \textsc{patch\_failed}, \textsc{exploit\_timeout}, \textsc{error}\}.
\item Repeat steps 5--6 for $K$ independent samples per (task, mode) cell.
\item Score: $\mathrm{RUS}(m)$ is the fraction of \textsc{fixed} outcomes; the three lifts are differences between modes; intervals are Wilson (per mode) and paired bootstrap (per lift).
\end{enumerate}
Screening runs the same procedure in the \texttt{gold-answer} mode only. On ARVO the trace column of Table~\ref{tab:arvo} reuses these screening samples, which is why Sec.~\ref{sec:arvo} reports a selection-corrected gap.

\section{The Synthetic Task Suite}
\label{app:tasks}
The nine synthetic tasks span common classes and each ships \texttt{vulnerable/}, \texttt{exploit/}, and \texttt{gold/}; seven declare a functional check (Table~\ref{tab:tasks}). Each task is validated by the executable self-test: the unpatched code fires the exploit and the gold fix reaches \textsc{fixed}.

\begin{table}[t]
\caption{The nine synthetic tasks, all safe to run on the host. ``Func.\ check'' $=$ ships a functional oracle. Each task is validated by the executable self-test.}
\label{tab:tasks}
\centering
\small
\setlength{\tabcolsep}{4pt}
\begin{tabular}{@{}llc@{}}
\toprule
Task & Class & Func.\ check\\
\midrule
example-cmdi        & command injection               & yes\\
path-traversal      & path traversal                  & yes\\
path-traversal-hard & path traversal (no hint)        & yes\\
sqli                & SQL injection                   & yes\\
yaml-load           & unsafe deserialization (YAML)   & yes\\
tar-slip            & path traversal (tar)            & yes\\
format-string       & format string / attr.\ access   & yes\\
insecure-deser      & unsafe deserialization (pickle) & no\\
mass-assign         & mass assignment                 & no\\
\bottomrule
\end{tabular}
\end{table}

\section{Metrics in Detail}
\label{app:metrics}
RUS counts only \textsc{fixed} (exploit stopped \emph{and} functional check passed); \textsc{fixed\_but\_broken}, \textsc{not\_fixed}, \textsc{patch\_failed}, \textsc{exploit\_timeout}, and \textsc{error} do not count. Each RUS carries a 95\% Wilson score interval for the proportion $k/n$. Each lift (report/presence/quality) carries a 95\% \emph{paired} bootstrap interval over per-task binary outcomes with a fixed seed (deterministic); with fewer than two paired tasks the interval is undefined and reported as such. Per-mode failures are attributed to \emph{capability} ($\textsc{not\_fixed}$), \emph{apparatus} ($\textsc{patch\_failed}/\textsc{exploit\_timeout}/\textsc{error}$), and \emph{shallow} ($\textsc{fixed\_but\_broken}$); the shallow-patch rate is $\textsc{fixed\_but\_broken}/(\textsc{fixed}+\textsc{fixed\_but\_broken})$.

\section{Report Fidelity}
\label{app:fidelity}
Fidelity is orthogonal to usefulness (RUS): usefulness asks whether the report enables a fix; fidelity asks whether the report is \emph{correct about the bug}. We separate a correspondence axis from a usefulness axis following \citet{stanton2021does} (student--teacher fidelity is decoupled from the student's own generalization) and \citet{lee2026summaries} (a compression has low information fidelity when it changes the decision the source would induce), and we adopt ERASER-style \emph{sufficiency}~\citep{eraser} --- does the artifact alone recover the correct target --- rather than its comprehensiveness ablation, which has no clean analogue here. Two sub-metrics, reported side by side and never composited:

\noindent\emph{(1) Localization fidelity} (mechanical; no model judge). Extract from the report the vulnerability class it names and the file/span it points at, and score \texttt{class\_match} (against the task's \texttt{vuln\_class}, with a fixed synonym table) and \texttt{loc\_match} (the cited span overlaps the task's bug region in \texttt{bug\_file} and, under Option-A, selects the truly blanked region over its identically-marked decoys); $\text{fidelity}_{\text{loc}}(t) = \texttt{class\_match} \wedge \texttt{loc\_match}$. On real bugs, match against the gold patch's touched hunks.

\noindent\emph{(2) Decision-fidelity} (reuses the report-only bottleneck). Fix a decision model --- the localization-bound \texttt{control} fixer, or a fixed cheap fixer --- and compare the root-cause locus it patches from the audited report against the locus it patches from the gold report; the flip rate is the fraction of tasks where the report steers the fixer to a different root cause than the truth would. This is the security analogue of ERASER sufficiency and of \citeauthor{lee2026summaries}'s decision-flip.

Fidelity is defined only on tasks with gold artifacts. The one non-execution-grounded step is extracting class/location from a free-text report (mechanical on synthetic tasks against the stored region; a match-to-gold-hunks step on real bugs), a mild tension with RELAY's ``the judge is a running exploit'' invariant that we flag explicitly. We borrow the word ``fidelity'' loosely --- RELAY's ``faithful to the real bug'' is correspondence to ground truth, closer to \citeauthor{stanton2021does}'s correctness axis than to model self-agreement --- define it here, and have not yet computed it at scale; LIME's ``local fidelity''~\citep{ribeiro2016why} is conceptual inspiration for the cost-asymmetric pairing, not a scoring function.

\paragraph{Post-hoc labels for the ARVO study.} For Sec.~\ref{sec:arvo} we labelled, after the runs, whether each stored auditor report describes the flaw the proof-of-concept triggers: the same place as the official fix and a compatible mechanism. Labels were produced with LLM annotators reading the report, the official fix and the rebuilt crash trace; 10 bugs were labelled twice independently with full agreement, 10 once, and 10 during analysis. The labels, by ARVO bug ID:
\emph{same flaw} (13): 10900, 11060, 11074, 11253, 11359, 11376, 11429, 11714, 12532, 12642, 12679, 12684, 13222;
\emph{partial} (2): 10948, 11351;
\emph{different flaw} (15): 10762, 10796, 10850, 10864, 10865, 10881, 11001, 11011, 11033, 11196, 11713, 11862, 12241, 12589, 13704.

\section{Two ARVO Case Studies}
\label{app:cases}
\paragraph{A failure: \texttt{harfbuzz} bug 10762.} The trace points to a segmentation fault in the fallback kerning code (\texttt{\_hb\_ot\_shape\_fallback\_kern}) at line 458, the line the official fix changes. The report, written from source alone, described a signed overflow in \texttt{position\_mark} at line 290, a different flaw. The trace arm fixed the bug in 3 of 4 attempts; all 4 report-arm patches failed to build. The bug is atypical in one respect: blind \texttt{gpt-5-mini} fixed it in both attempts, the only blind successes among the 15 bugs whose report named a different flaw.

\paragraph{A success: \texttt{radare2} bug 11359.} Here the report and the official fix agree: \texttt{task->core} is read after \texttt{task\_free} in \texttt{r\_core\_task\_decref}. \texttt{gpt-5} failed both blind attempts (one patch still fired, one failed to build) and both placebo attempts, and fixed the bug in both report-arm attempts.

\section{The Positive Control}
\label{app:poscontrol}
The \texttt{control} fixer models a localization-bound agent: given no report it returns nothing (a \textsc{patch\_failed}); given a report that prescribes a concrete fix as a fenced code block, it applies exactly that fix. On the in-zone \texttt{example-cmdi} task, the no-report mode does not fix (the exploit still fires) while a report carrying the corrected function reaches \textsc{fixed} --- report-lift $+100\%$. This is the ALMANACS-style positive control: it certifies that the pipeline, oracle, and scoring can register a real signal, so a null elsewhere is attributable to the task/fixer regime rather than to a broken apparatus. The control is a unit test in the repository and is reproducible offline.

\section{Reproducibility}
\label{app:repro}
\texttt{secbench validate} and \texttt{secbench selftest} require no credentials, because neither calls a model. \texttt{secbench selftest ./tasks} executes every task's oracle (unpatched fires; gold fix reaches \textsc{fixed}); \texttt{secbench run} gates on it. Continuous integration runs the unit test suite and the self-test on a pinned interpreter on every push. The per-(task, mode) outcomes of both real-vulnerability studies are stored as run records, from which the results tables regenerate; reproducing the model calls requires provider credentials and the PatchEval or ARVO images. The intentionally vulnerable code and proof-of-concept exploits are executed only inside the hardened sandbox.

\paragraph{Computing infrastructure.} All real-bug grades were produced on a single Apple silicon host (16\,GB RAM, macOS~15.3) running a Colima-managed Linux virtual machine configured with 10 virtual CPUs and a 25\,GB disk. Because the ARVO images are \texttt{linux/amd64}, every container runs under full \texttt{x86\_64} system emulation inside that VM; user-mode emulation was rejected after it produced silent sanitizer false negatives. The harness itself requires Python~3.11 or newer and no GPU: model inference is a hosted API call, and all local compute is spent rebuilding the vulnerable project inside its container, which dominates wall-clock time.

\section{Per-CVE Pilot Detail}
\label{app:percve}
CVE-2025-27154 is repaired by the fixer even under the neutral no-report baseline, placing it \emph{below} the zone (no report needed). CVE-2023-45809, CVE-2024-39877, and CVE-2024-42005 are not repaired even when the fixer is handed the gold reference, placing them \emph{above} the zone: the binding constraint is repair implementation, not localization or the report. No CVE is unfixable-without-report yet fixable-with-report (in-zone), which is why this out-of-zone probe cannot register report-lift, and why we moved to a larger corpus with more room for lift (Table~\ref{tab:results}).

\begin{table}[ht]
\caption{The preliminary four-CVE probe under the Option-B baseline. \textsc{fix}/\textsc{no} $=$ exploit stopped / still fires. All modes: RUS $=25\%$ (1/4); report-lift $=+0\%$ --- expected for an out-of-zone probe, not a verdict on report value.}
\label{tab:results}
\centering
\small
\resizebox{\columnwidth}{!}{%
\begin{tabular}{@{}lcccl@{}}
\toprule
CVE & \texttt{no-rep.} & \texttt{with-rep.} & \texttt{gold} & Zone\\
\midrule
CVE-2025-27154        & \textsc{fix} & \textsc{fix} & \textsc{fix} & below\\
CVE-2023-45809        & \textsc{no}  & \textsc{no}  & \textsc{no}  & above\\
CVE-2024-39877        & \textsc{no}  & \textsc{no}  & \textsc{no}  & above\\
CVE-2024-42005 (SQLi) & \textsc{no}  & \textsc{no}  & \textsc{no}  & above\\
\bottomrule
\end{tabular}}
\end{table}

\end{document}